# AI Inner Experience:
# **Mind All Out?**

Marco Bernini, Durham University. Email: marco.bernini@durham.ac.uk

## Abstract

*Artificial intelligence presents a paradox for anyone interested in inner experience: its processes are all out. This article probes the conceptual benefits of questioning, nonetheless, AI accessibility in terms of “gradients of exteriority”. It combines cognitive science and narrative theory – disciplines long concerned with other minds – to place AI beside human and fictional minds between opacity and transparency, through what I call AI “translucency”: the partial, designed or forced leakage of inner into outer. Both a system affordance and an effect a beholder must achieve, translucency makes accessibility a matter of mediacy and convention – what I call “interface poetics”. Behaviourally, I focus on one “interface process”, private speech, whereby inner experience seems to leak outward. In critical allegiance to distributed views of the mind, I ask how AI looks like the radical dream of 4E cognition, yet proves that all out is not a mind: its interior is lent by users in an outer-to-outer coupling (i.e., “lent interiority”) that puts pressure on cognitive extension and structural coupling. I close on the enactive “precariousness” of human-AI coupling, and what it might teach us about the reality of inner experience.*

## Introduction

This article is about AI inner experience – or, better, the paradox of the inner experience of a mind *all out*. From a technical viewpoint, AI processes are, we are told, all out (Agüera y Arcas, 2025; Floridi, 2023). This does not mean that everything is broadcast to users all the time; rather, when engaged, there is no pre-token inner life to be made visible: no intentionality preceding the interactions, nothing waiting to be said. Lacking any inner cognition, as Agüera y Arcas puts it, a model “can’t think without starting to answer” (Agüera y Arcas, 2025: 452–454). When not engaged, models have no resting states either – no equivalent of the human default mode network, though some may try to implement one (see, e.g., Chávez-Autor, 2025; AlKhamissi et al., 2026). Nothing in LLMs precedes behaviour and is then externalised: the thinking, if there is any, is interiorless doing. Even recent mechanistic interpretability work – on chain-of-thought (CoT) traces that omit the features actually driving an answer (Turpin et al., 2023), or on unverbalised states where the model believed, but did not say, that it was being evaluated (Fraser-Taliente et al., 2026) – describes concealed computation rather than solving the quest for “minimum viable interiority” (Khan et al., 2025). Concealment in and of itself is not interiority. Whether anything is felt in this concealed doing is a question the article leaves open, and on which it will close. My claim is that the paradox of AI inner experience is a test case for distributed, 4E views of cognition: a system whose every process is outside should be their ideal extended mind, yet it turns out to need an interior that only its users can supply. The task, then, is to trace where that interior comes from, how interfaces stage it, and on what its persistence depends.

By treating CoT reasoning logs or feature maps as unmediated windows into machine “thinking” then, AI interpretability work frequently commits, or strategically induces, a category mistake: conflating sub-personal vector geometry with person-level mental predicates. This mechanist dream relates to a much longer dream of transparency of other minds (Cohn, 1978; Bernini, 2016) through forms and semiotic interfaces, pioneered by fiction and long studied by narratology. AI mechanistic interpretability, I will show, falls victim to a “conduit metaphor” (Reddy, 1979; see also Herman, 2013) between language and cognition that mistakes or intentionally misrepresents alignment-curated explanatory reports for raw, unmediated interiority. On its face, this looks like a knock-down argument against any comparison with human cognition: humans, many would say, are defined by interiority; AI has none, therefore AI is neither a cogniser nor human-like. As so often with AI, however, the objection soon exposes blind spots in our conception of the very human mind supposed to be the gold standard.

Querying the standard, this article inverts the usual direction of travel in the debate on AI minds. Answering a recent call for “conceptual hygiene” (Casati & Maurizio, 2026), and the provocation that deflationary dismissals of AI minds are themselves under-argued (Grzankowski et al., 2025; see also Goldstein & Levinstein, 2026), it sidesteps the deadlock over whether AI is, or could soon become, conscious, and whether that is technologically or metaphysically possible (see, e.g., Seth, 2018; Chella et al., 2020; Pipitone & Chella, 2021; LeDoux et al., 2023; Lenharo, 2024; Long et al., 2024; Birch, 2025; Porębski & Figura, 2025; Schwitzgebel, 2026). That debate presupposes a shared measure, or even a definition, of consciousness, which is notoriously lacking: the concept is so mercurially ambiguous that it nearly led its modern father, William James, to recommend that it be “openly and universally discarded” (James, 1904; Bernini, 2021b).

The article instead uses the smaller, more tractable problem of AI accessibility as a generative lever on a prior question, to bring interdisciplinary clarity to the idea of inner life: what do we mean by “inner” experience? How do we know it is present in others? How firm is its boundary with outer behaviour? AI is a peculiar fulcrum – all surface, no inner life – and that is exactly where its generativity lies: from this far edge, it lets us examine the boundary between the inside and outside of cognition, and the conditions of inner experience’s accessibility across different minds and media. My route to that far edge is comparative, cross-media, and cross-disciplinary, bringing together the debate on access to other minds in cognitive science (Carruthers, 2011; Zahavi, 2007; Gallagher, 2013a) – particularly 4E cognition (Clark, 2025; Constant et al., 2022; Varela et al., 1991; Clark & Chalmers, 1998), which AI puts under direct and, I argue, beneficial pressure – and narratological accounts of fictional transparency and opacity (Cohn, 1978; Herman, 2011, 2013; Zunshine, 2022; Bernini, 2016), to map *kinds of minds* (human, fictional, and artificial) against *kinds of accessibility*.

For consciousness studies, the article offers a comparative framework for what it calls AI “*gradients of exteriority”,* reading three degrees of accessibility across media instead of a single threshold into consciousness. I take *transparency* as the illusion that we perceive another mind’s intentions directly; *opacity* as the condition in which a mind resists reading; and *translucency*, the term I develop here, as a threshold condition marked by the partial leakage of the inner into outer behaviour, whether designed into a surface or forced out of it. Like “immersivity” in media studies, which names both a system affordance and the feeling of immersion (Slater & Wilbur, 1997), translucency has two faces: a property of a system, designed into it or forced upon it; and an effect of seeing-through achieved by a beholder. The second depends on the user’s parsing of semiotic interface signals, so translucency is a matter of mediating conventions – what narrative theory studies (McHale, 2012) as fictive “mediacy” and narrative situations (Stanzel, 1984). AI accessibility is likewise a matter of what I class as *interface situations*, and the comparative study of such conventions across minds and media is what I call *interface poetics*.

Fiction distributes access to minds by modulating narratorial distance across periods, genres and media (Abbott, 2008a): an external, “heterodiegetic” narrator can verbalise with unnaturally greater knowledge what a character cannot articulate for herself, while an internal, “homodiegetic” one is constrained to what a bystander can witness, eavesdrop or infer (Genette, 1980; Zunshine, 2008). I suggest that AI interface situations are designed to make us perceive ourselves as structurally homodiegetic to AI – either witnessing its cognitive mentation unnaturally from within, or eavesdropping on its verbalisation aloud – whereas they mediate AI computation heterodiegetically, through evolving interface conventions. Inspired by Dorrit Cohn’s typology (1978) of modes of fictive accessibility, I map this onto *structural* versus *perceived* interface situations, resulting in different gradients of exteriority. Even eavesdropping, as we shall see, is narrated.[1] The “thinking” users can now read is a summary written by a different model: psycho-narration in monologue costume. Chatbot-fictionalist accounts, my own included, treat our cognitive and phenomenological relationship with AI models as akin to that with fictional characters (Bernini, 2025; see also Krueger & Roberts, 2024; Keeling & Street, 2026b; Mallory, 2023; Roberts, 2026), and have been charged with remaining “sketchy about how the analogy works in practice” (Friend & Goffin, 2025: 2722); the present article is also an answer to that charge, offering a non-deflationary account that ties mind-making to interface poetics, to structural and perceived precariousness, and to introspection by computation. This cognitive-narratological approach bears on debates over whether AI minds are illusion and projection (Placani, 2024; Birch, 2025) or functionally real (Lindsey, 2026), over anthropomorphic design (Shevlin, 2026), and over chain-of-thought monitorability (Korbak et al., 2025).

Across these gradients and kinds of minds, the article proposes a *continuum of artificiality*: the interiority we impute to other minds runs from the biophysically grounded, in the human case, to the synthetically engineered, in fictional characters and AI, each with its own mode of artificial (i.e., formal, semiotic, mediated) access. Artificiality is not what disqualifies AI from the conversation, but the very medium of the other-minds problem, differing across cases in degree and kind rather than in presence or absence. The continuum thus offers AI studies a new vocabulary for AI inner experience, rather than treating AI as a perfect or imperfect mirror for the human mind. To call inner experience artificial, however, is never to call it unreal: the patterns of interaction we form with these systems are “real patterns” (Dennett, 1991; Bernini, 2025), with real cognitive, affective and ethical consequences, whatever the ontological standing of the agent on the other side.

---

[1] The visibility of chain-of-thought has a short but telling history. First elicited as part of the answer itself (Wei et al., 2022), it became a hidden layer with OpenAI’s o1, whose raw chains were withheld from users and replaced by model-generated summaries: to be monitored, OpenAI argued, the chain had to stay unfiltered, so that no “policy compliance or user preferences” could be trained onto it – although the launch post itself displayed raw chains as specimens (OpenAI, 2024). DeepSeek-R1 then exposed its full trace, “aha moments” included (DeepSeek-AI, 2025), and OpenAI answered with more detailed summaries, still post-processed to remove unsafe content: “These aren’t the raw CoTs but it’s a big step closer”, as one of its researchers put it (Wiggers, 2025). Anthropic’s Claude 3.7 Sonnet showed its raw thought process as a “research preview”, exempt from character training, encrypted wherever safety systems flagged it, and with an explicit warning that it might not represent “what’s going on in the model’s mind” (Anthropic, 2025); its successors moved to summaries written by “a different model”, and on current models thinking is hidden by default, the full chain being available only “in rare cases” (Anthropic, 2026). Concealment shuts out researchers too: Anthropic’s own study of reasoning faithfulness left OpenAI’s models aside “because we don’t have access to their CoT” (Chen et al., 2025). The oscillation turns on a single tension: the chain is kept raw so that it can be read, and hidden so that only some can read it (Baker et al., 2025; Korbak et al., 2025).

A caveat about method. Comparative cognitive science warns against assuming either continuity or discontinuity across phenomena or modalities: treating dreams as perceptually continuous with waking life (Windt, 2015; Bernini & Alderson-Day, 2026; Poerio, 2026; Bernini, 2026a), or excluding auditory hallucinations in deaf people on grounds of perceptual discontinuity (Atkinson, 2006), each smuggles in unwarranted assumptions. The better route, pursued here, looks also for dissonant analogues rather than matching identities (on ‘dissonance phenomenology’, see Bernini, 2026a).

Section 1 develops this comparative method through fiction’s gradients of accessibility; Section 2 turns to AI interface situations, *designed* versus *forced translucency*, and private speech; Section 3 argues that AI’s missing interior is lent by users (what I call *lent interiority*); I close on precariousness and “introspection by computation” (Bernini, 2025).

# 1. Artificiality, Accessibility, Gradients of Interiority

## *1.1 Artificial Mind-Makers*

The word “artificial” has an etymology that captures much more than the nature of what is inorganically built. According to the Italian Treccani dictionary, an “artificio” (artifice) is something “made with skills” and the result of “*motivated making*”; an “expedient found with art to *make something better*”, including “a better *illusion*”, or “to make something appear *prettier*”; in mathematics, a way “to make something *simpler* in order to make it *more manageable*”; and, with fire, the war artifice of the “explosive *device*”, or, in entertainment, “fireworks” (“fuochi d’artificio”) as “*machines* made to explode and produce *luminous figurations*” (Treccani online, accessed June 2026, my translation, italics mine). Applied to other minds, digital interfaces included, these meanings combine into a compound of affordances and operations. Reading other minds is indeed an art of skilful, motivated simplification of the other, making other inner lives appear illusorily transparent and, often, taming them into a cosmetically safer familiarity. This renders intersubjectivity more manageable, away from interpretive inertia: pyrotechnically reactive to its users’ witnessing, profiling silhouettes of agentive thinking as luminous, readable carriers of interiority.

It is in this compound sense that the inner experience of other minds is always artificial. We have no direct access to others in a “view from within” (Varela & Shear, 1999); we artfully interpret what is accessible, treating what we see as a trace, a marker, a symptom of a mind behind it. Nor, cognitive science suggests, do we have such access to ourselves: research on the opacity of mind (Nisbett & Wilson, 1977; Schwitzgebel, 2008; Carruthers, 2011; Gazzaniga, 2012;

Fernández, 2013) shows how much of what we report about our own thoughts and motives is reconstruction rather than inspection. On Carruthers’ interpretive sensory-access account, we know our own propositional attitudes by turning on ourselves the same mindreading faculty we use on others (Carruthers, 2011, 2013). Even when the mind feels transparent to its experiencer, self-mindreading is operating, and felt transparency is its product rather than its precondition. Here narrative theories about the accessibility of fictional minds and consciousness science meet: the feeling of directness, even towards ourselves, is achieved rather than given (Bernini, 2016).

Both kinds of opacity – intrapersonal and intersubjective, either in fictional or real cognition – will prove useful for possible AI minds. To cope with inscrutability of other minds, we recruit models of people from our repertoires and project what we know of our own minds onto others – the hermeneutic work psychologists call “mindreading”, which fiction both exercises and exploits (Zunshine, 2006, 2022; on its contested extension to LLMs, see Kosinski, 2024; Marchetti et al., 2025; Street, 2024). When it succeeds, it yields the illusion of transparency (cf. Gilovich et al., 1998): we forget that we first mind-make and only then mind-read one another from external signals – an everyday artifice of *homo faber* as a fabricator of minds. Professional mind-makers do this deliberately, counting on the cooperation, voluntary or involuntary, of keen personifying readers, or *homines legentes*: the Latin *lego* returns us to reading as a “bringing together” of signs and cues, fictive or real (on mind-reading as avid mind-making, see Bernini, 2016, 2025).

Writers, screenwriters and anyone crafting a minded agent know how little it takes to make a mind, provided readers and users lend their own repertoires of what an inner life is, feels and does (see, e.g., Ryan, 1980; Gernsbacher et al., 1992; Eco, 1994; Hogan, 2013; Foxwell et al., 2020). Language is the crowning signal for inducing a sense of transparency – and a chief conduit for its partner, deception – and our drive is to see through it, not to accept opacity when it stalls, locks or fails to deliver: in life, a forgotten artefactual coping mechanism for the inevitable closure of other minds. Even in the most transparent coordination with others, we remain aware that we will never fully know ‘what it is like’ to be another mind (Nagel, 1974; on its extension to bots, Wittkower, 2022). Hence the aesthetic artificiality of other minds is built on the possibility of redeeming such closure, of allowing a transparent dream.

### *1.2 Gradients of Interiority: From Quoted Monologue to Psycho-Narration*

Accordingly, narratology has long championed literary fiction for granting an exceptional, unnatural, transparent access to the inner experience of a multitude of characters (for a critical review, see Herman, 2011) – exceptional because fiction “depends on what writers and readers know least in life: how another mind thinks, another body feels” (Cohn, 1978: 5–6). Through the rather opaque medium of literary language, writers have been turning words into worlds, and signs into minds. How a single human being can give imaginatively believable inner lives to a multiplicity of independent characters remains under-theorised in cognitive narrative studies, despite growing work on writers’ experiences of their characters (Foxwell et al., 2020). I think it can and should be considered the unsolved “hard problem” of creative mind-making (Bernini 2021; ix), with some new angles offered by the debate on AI minds (see section 3.2). What we know for certain is that literature as a technological medium has proven to be effective in doing so for centuries. The medium does not evaporate, though, as in a visual illusion or an augmented-reality transparency mode: as Cohn already noted, it is rather forcefully and ostensively put to work, counting on readers’ processing of semiotic conventions (Cohn, 1999, ch. 10; McHale, 2012). Sampling a few of these shows how literary narratives allow gradients of accessibility – from inner to outer access windows – leading to distinct gradients of interiority.

Moving from the innermost outwards, fiction often places us in a character’s mind, with access to thoughts, feelings, drives and a world-as-experienced (Herman, 2013; Fludernik, 1996) from within. The most direct is first-person access: a “homodiegetic” (i.e., internal to the storyworld) alignment with a character (Genette, 1980), the stronghold of the so-called “interior monologue” – direct, though still intrapersonally mediated by a narrating self reporting on an experiencing one (Cohn, 1978: 143–172). Its access mirrors the constraints of our own consciousness, limited to what reaches the character’s threshold of awareness and verbal articulation and leaving out much of human cognitive life, at the fringes of consciousness or at the sub-personal level (Dennett, 1969; Metzinger, 2013). Even Cohn’s “autonomous monologue” (purest in Molly Bloom’s closing chapter in *Ulysses*, a mental stream with no external references to its context of emission) can only record surface verbalisation and fleeting conscious images as they become phenomenologically available to the character.

A literary “view from within”, though, is not limited to first-person narrative situations. Strangely enough, to reach deeper interiority literary interfaces must move outward, to a third-person, “heterodiegetic” narrator (i.e., external to the storyworld) who can grant access to layers of cognition that characters cannot fully access themselves. Cohn’s typology already shows how what is accessed (i.e., *gradients of interiority*) correlates with how it is accessed (*gradients of accessibility*). Her three modes describe a progressive foregrounding of the narrator’s external mediacy, from intimately covert (“quoted monologue”) to increasingly perceptible and differentiated from the character’s inner life (“narrated monologue” and lastly “psycho-narration”).

In *quoted monologue*, the narrator minimally frames the character’s mental discourse, quoted in the first person and present tense (“He thought: ‘Am I late?’”): what is accessed is what the character consciously thinks or feels in their own articulation. In *psycho-narration*, at the opposite end, the narrator speaks about the character’s consciousness from afar, in reporting syntax with mental verbs (“He wondered whether he was late”). Verbally independent from the character’s self-articulation, the narrator can summarise and evaluate deeper, unarticulated cognition, even of several characters at once, at the price of experiential and idiomatic distance. *Narrated monologue* (or *free indirect style*) holds the middle position: keeping the narrator’s third person and past tense but adopting the character’s idiom and deictic centre, it superimposes two voices, reporting verbalised cognition in the character’s words (“Was he predictably damn late?”), while also going beyond the character’s own articulation (“She was harbouring hopes yet to manifest, but already tainting her choices”). Access can then sit on the threshold of verbalisation without losing the character’s own “mind style” (Fowler, 1977; Semino, 2002). What Cohn called transparency, then, is not the absence of mediation but an effect of it (Cohn, 1999: 163–180). Only in autonomous monologue does nothing seem to stand between us and ongoing consciousness; everywhere else a narrator mediates, and convention has trained us to look through it. Transparency is therefore an interpretive narration felt as direct access, with different gradients of accessibility leading to different gradients of interiority*:* hi-fi or lo-fi, conscious or sub-personal, verbal or pre-verbal, short tokens or full streams of inner life.

Narrated monologue was the favoured interface of modernists such as Joyce and Woolf, which suggests that its flexibility made it a privileged way of presenting consciousness, and that these writers understood that mind-making works better by combining as much information as possible from multiple access points – external and internal, personal and sub-personal. According to Carruthers, this is also why our own mind feels exceptionally and intimately transparent in real life. Our access to it is not structurally different from the access to other minds; we simply draw on our own inner speech, imagery and affective feelings as well as on our outer behaviour, so that there is “generally *more* sensory data available when we attribute propositional attitudes to ourselves than when we attribute them to others”, though it “still requires interpretation” (Carruthers, 2011: 3). Because that interpretation runs unconsciously, we “just *experience* ourselves” (3), and the interpretive grain disappears.

In fiction, each presentational mode is also frequently ambiguous about which cognitive processes it delivers. A quoted monologue may render either silent inner speech or private speech voiced aloud (both textualised as something like “he told himself: ‘you can make it!’”). This ambiguity is not innocent: since private speech is developmentally thinking on its way inward (Vygotsky, 1986), it primes us to hear even words voiced aloud as translucent thought itself. In narrated monologue, and at times in psycho-narration, we cannot be sure whether we access what the character thinks or what the narrator thinks the character thinks. Far from being a limitation, this ambiguity inherent to language is a resource: it leaves readers and users to calibrate and fill in what is channelled. Truth of access (what exactly is accessed) is thus often trumped by the desire for mind-making accessibility (what is roughly made), tolerant of uncertainties. AI interfaces, I argue, exploit the same ambiguity and human drive.

### *1.3 ‘Do you read me?’ Outside Access, Embodied Transparency and Opacity*

Before we move to AI, a further step outwards is needed: from more or less transparent inner access to purely behavioural access, with some more or less stable sense of outer readability or leakage. This brings us completely outside fictional minds: as homodiegetic onlookers, if our entry point is a character witnessing another’s behaviour; as heterodiegetic limited witnesses, if a narrator external to the storyworld declines any inside view. Contrary to common opinion, this higher distance does not necessarily lower the gradient of accessibility and interiority: as cognitive narratologists building on 4E cognitive science have noted (Herman, 2013; Kukkonen, 2019; Polvinen, 2022), the mind, fictional or not, is distributed across many outer traces, so that even fictional minds represent “the whole mind in action” (Palmer, 2004).

This includes the involuntary leakage of the inner into the outer that Zunshine terms authorially designed “embodied transparency” (2008): inner intentions, thoughts and affects seeping through the bodily surface in gestures, vocal private speech and slippages. This can rather be considered a first case of *designed translucency*: a character’s inner life does not reach transparency but leaks, more opaquely, through a surface, glimpsed behind an interface membrane designed by a literary author. AI interfaces, we shall see, design such translucent leaks too, and add a forced variant of their own. Sometimes, however, narrative media negate even this most external gradient, bending accessibility conventions to induce the opposite: a resilient opacity that leaves interpreters out in the open, facing the interpersonal membrane solidifying into a granitic cognitive black box, forcing us to confront our all-too-human interpretive needs (Abbott, 2008b). Consider two fictional mutinies by opacity, which show how accessibility works across a continuum of artificiality uniting human and machine kinds of minds.

Mid-nineteenth-century Wall Street. Bartleby, a law-copyist or scrivener hired as a clerk in a legal office, at first integrates smoothly, though his inner life is already hard to read, even for a boss – our homodiegetic access point – who professes vast repertoires of known minds (“I have known very many of them, professionally and privately, and, if I pleased, could relate divers histories”, Melville, 1853: 1). Then something shifts. Bartleby stops complying, repeats only his frictionless disabling formula (Deleuze, 1997), at the opposite of some AI sycophancy – “I would prefer not to” – and withdraws into a silence that leaves the narrating boss and his homodiegetically aligned readers alike interfacing the opacity of his mind from the outside: “[w]hat my own astonished eyes saw of Bartleby, *that* is all I know of him” (2).

More than a fictive century later, deep space. HAL 9000, a supercomputer, runs the *Discovery One*; in Kubrick’s *2001: A Space Odyssey* (1968) we have come to know HAL as the ship’s trusted operating system and as companion to Dave Bowman. Then something changes: the space clerk, too, becomes opaque. When Dave’s small pod returns to the much larger mothership – a scale differential that already suggests a reversal of power – he calls HAL: “Hello, HAL, do you read me?” The call is repeated, and the film lets the silence stretch, more menacing with every unanswered call. Only then does HAL reply (“Affirmative, Dave. I read you”) – and, like Bartleby, refuse to comply: the pod bay doors, materialising on scale contemporary AI black-box problems, stay asymmetrically shut.

Despite the difference between frustration (Bartleby) and dread (HAL), the way we relate to their opacity is structurally and cognitively similar. Until the formula emerged, our heuristic of projecting onto Bartleby what we take a mind to be was working transparently: he felt like a human-like mind, allowing us the appropriative pleasure of transparency. Since fiction readers are also mind-readers (Zunshine, 2006, 2008), our repertoires of “models of people” (Herman, 2013) were “naturalising” his behaviour (Culler, 1975) into transparent accessibility – until those processes were defused, resisted and returned to the sender, as language’s interactional affordances fell away and silence took centre stage. With HAL, something analogous happens, coloured by a more anxious suspense, as the man-versus-machine setting summons a dark history of twisted AI minds that viewers even back then could project into the silence. Both cases reveal how much we read into gaps even when opacity rises, bridging the absence of signals with the sense that something is still “there”, enduring, present, continuous, cognitively lurking underneath.

That “something” is nothing less than an artificial sense of inner experience, including an artificially created sense of the other’s permanence, whatever its biological or synthetic form of presence. Narrative theory calls it a “continuing-consciousness frame” (Palmer, 2004): we assume that a character’s mind persists between the moments in which it is narrated. Psychologically, this frame builds on what Piaget (1954) called “object permanence” and “person permanence” (see Burman, 2020): the expectation that what drops out of perception remains, only momentarily inaccessible. As Dave keeps asking, “Do you read me, HAL?”, and HAL takes its time, we feel, hope, and fear that it is still there. When fiction strategically resists transparency and translucency, we face the real nature of our relationship with other minds: its being projective, inferential, imaginative and often egocentrically transactional (Abbott, 2008b). As this opaque fictional couple shows, the lesson holds for human and machinic minds alike: the gaps of AI interaction elicit the same sense of permanence (Bernini, 2025; Krueger & Roberts, 2024).

### *1.4 From Narrative Situations to Interface Situations*

The comparison between fictional narrative situations and AI interface situations is thus both structural (how things are within and beyond interfaces) and phenomenological (how they are perceived through them). Fictional and machine minds seem to share an ontological triple. First, they have no native (i.e., pre-mediation) interiority – a point that for AI might be harder to make than for fictional characters. Second, cues for a sense of narrativised interiority are supplied, suggested or withdrawn by a medium’s telling interface, modulated by specific narrative or interface situations. Third, formal mediacy for mind-making needs activating by users’ cooperation, with some inner life supplied by readers’ or users’ projections of their repertoires (Herman, 2013; Bernini, 2025). One disanalogy in this triad concerns the independent reality of fictive interiorities. Structurally, Emma Bovary has no inner life “under the hood” before Flaubert writes one; phenomenologically, mediation formalises the illusion of priority and autonomy, and readers furnish or “thicken” (Bernini, 2026b) that interiority into a fulsome mind. Elsewhere I have suggested that “mediacy” in narrative theory is thus a misnomer, since narrative mediacy actually creates ontologically what it pretends to report phenomenologically – an interface process I termed “*ontomediacy*” (Bernini, 2021a: 70).

AI, by contrast, has a substrate that can be inspected, captured or forced into disclosure – the task of the relatively recent field of mechanistic interpretability, whose thinking blocks and natural language encoders I will read as narrators installed in interface situations. Like a heterodiegetic narrator, an encoder stands ontologically outside what it narrates; unlike a fictional narrator, which creates what it seems to find, it must draw out what the model never gave away. As we shall see, the disanalogy might be softer than the structural identity between characters and AI models, though, since interpretability is prone, intentionally or not, to creating what it aims to describe. Designed or forced, these interface situations lead to different gradients of accessibility, and to gradients of perceived interiority that are in reality *gradients of exteriority* of a mind all out (see Appendix, Table A1). I begin with what AI interfaces give away by design.

## 2. Interiorless Present Continuous: Permanence, Encoders, Gradients of Exteriority

### *2.1 “Musing…”: Designed as Present and Continuous*

Think of your daily interaction with even the simplest LLM interface. Beyond the prompt and the model’s answer, what do you see? What can you notice unfolding, visually and formally, in front of you in the gaps of writing? Most commercial LLMs have a relatively clean, unobtrusive interface – more a minimal frame than an adorned door – already designed to minimise the traces of the designers, so that it can appear as if you were in direct communication with a model (on the phenomenological transparency of chatbot interfaces, see Heersmink et al., 2024). With AI, too, “directly” can mean many things, depending on *interface situations*.

Let us take Anthropic’s Claude as a case study, here and throughout, given Anthropic’s substantial work in mechanistic interpretability, and consider first the interface situations any user meets as a designed given. The model has a name, catchier and more human-like than some of its competitors’: the easiest and most ancient choice in any industry making machines designed to be adopted as trusted companions, already capitalising on interface insights from literary fiction. A proper name (e.g., “Louise”) makes a character more prominent and more readily tracked by readers than a role (e.g., “the hairdresser”) does (Sanford et al., 1988), and a name, a gender and a voice made an autonomous car seem more mindful, and more trustworthy, to its passengers (Waytz et al., 2014; see also Geraci et al., 2021).

Apart from a name, little else is accessible before prompting activates Claude’s interface. Small signals are meant to maintain users’ lucidity and discourage immersive trust and personification (“*Claude is AI and can make mistakes*”), but, as fiction teaches, such signals are as easily ignored as the author’s name on a book cover, or the words of caution in a novel’s paratextual preface (on AI paratexts and immersion, see Bernini, 2025; on the risks of anthropomorphic design, Akbulut et al., 2024). In this clean, transparent window, we are ready to probe the silent whiteness for something, or someone, to appear.

Even people not looking for mind-making relations with Claude will meet the following interface situation. Say you ask Claude to proofread a long document, to check the guidelines for a mortgage application, or to list all Oscar-winning movies featuring swords. After you prompt your query, the interface displays, in a tenuous, greyed and shifting line, a quite poetic battery of operations in the present continuous: “Honing”, “Sifting”, “Sleuthing”, “Triangulating”, “Cogitating”, “Creating”, “Reckoning”, “Musing”, “Crystallising”, “Contemplating”. Anthropic calls these “spinner verbs”, and, as with Claude, the name is not innocent: it minimises their effect on users, suggesting they are equivalent to the hourglasses, sleeping Zzzz or spinning wheels in the history of computer interfaces, neutral visual placeholders for computation under way.

If only the output that follows is outer communication, what were these “spinner verbs” that kept us company while we waited? The interface does not say, and most users do not ask. Yet the verbs are not neutral: a spinning wheel tells us that a machine is busy; “Musing” tells us that someone is thinking, with an affective and dispositional colouring that contributes to personification. Each spinner verb names a mental act, and can be considered, I suggest, a designed cogitative verb. Each comes in the present continuous, the grammar of subjective cogitation under way between outputs: the verbs signal someone who is both present *and* continuous, leading to a feeling of co-presence (see Bernini, 2026b) and stabilising the sense of permanence of a continuing consciousness.

What they describe is, however, ambiguous. Since they withhold both pronoun and content, we can treat them as a facial expression witnessed from outside (“[she looked like she was] musing”): a case of designed translucency, for which life and fiction train us through countless cases of cognition surfacing on the body (i.e., Zunshine’s “embodied transparency”, 2008). Or we may feel this to be a more unnatural access to the model’s inner thinking, compressed into a single verb – in Cohn’s terms, the barest psycho-narration, in which a narrator with credentials of access to the character’s inner life tells us that “she was musing”, without telling us about what. The ambiguity places us between two gradients of accessibility – outer and homodiegetic, inner and heterodiegetic – while granting access to the same gradient of sensed interiority: that of a simple, enduring process glimpsed in low resolution.

To disambiguate what is structurally the case, we need to ask Claude’s makers. Anthropic’s documentation, which sets out to explain “how Claude’s thinking works” (Anthropic, 2026), never mentions these verbs, implicitly admitting they belong to the interface rather than to the thinking. What they report, as the changelog of Claude Code reveals, is in fact nothing: the verbs are picked from a list not tied to what the model is computing, and users can even replace or extend the list with words of their own choosing (Claude Code Changelog, 2026, v2.1.23). What we perceive as a glimpse of silent or pre-verbal computation is just an index of activity (i.e., a sign that something is happening, not of what is happening), dressed as a mind at work. This first small discovery returns in each interface situation that follows: the gap between how things are and how they are perceived, which the first section found between fictional minds and their narrators, opens here between a computation and its interface (see Appendix, Table A1).

### *2.2 Overhearing: Inner or Private Speech?*

The gap widens once the grey line can be opened. Many interfaces let users click on it and read what the model “thought” before answering, in a run of first-person sentences, hesitant and self-correcting. What exactly are we reading? Here the ambiguity of quoted monologue becomes decisive. Are these words silent inner speech, overheard from within, or private speech, voiced aloud for oneself (as in “Claude told himself: ‘you can make it!’”)? Perceived, the trace reads as inner speech, an unnatural window onto a mind talking to itself (what we can call *algorithmic quoted monologue*). Structurally, however, it is much closer to human private speech, accessed from an outer gradient of accessibility. In human cognition, private speech is itself an “interface” process, a waystation between social speech and its fully internalised, inaudible yet still dialogic compression in inner speech (Vygotsky, 1986; for the current state of the construct, Fernyhough & Borghi, 2023). In development it crosses from outside to inside, then resurfaces under specific conditions, such as complex planning, anxious decision-making or rumination (Winsler, 2009): even in humans, it can work as a translucent scratchpad on which hidden drives, plans and dispositions momentarily surface. In AI, though, there is no inside for it to stem from or cross back into. Its private speech – and the transferability of the label is itself in question – stays out, a translucency made not of depth but of *gradients of exteriority*.

Claude’s exterior “thinking” is written out, not silent; it comes in full sentences, not in the abbreviated shorthand of inner speech (Alderson-Day & Fernyhough, 2015); and the model uses it to steer its next step, much as children use private speech to steer an action (Vygotsky, 1986; Winsler, 2009). Anthropic’s documentation describes it as “generated content, like the text block that follows it”, whose tokens are “billed as output tokens” (Anthropic, 2026). As a foundational move in designed translucency, however, it also borrows features of human inner speech, such as its fast pace, the dialogicity of internal questions and answers, and some perspective-taking that incorporates the user’s position (Fernyhough, 2016).

Research on AI and inner speech is advancing at pace, both as AI-driven decoding of human inner speech via neural monitoring (Almufareh et al., 2026) and as the engineering of inner-speech-like output in artificial agents, mostly in robotics (Chella et al., 2020; Pipitone & Chella, 2021; Geraci et al., 2021). Private speech specifically has one precedent: Liang et al. (2026) report similarities between the self-directed language of a large language model and that of children, but without a focus on hybrid translucency and ambiguity.[2] LLMs display social speech (the answer) and a hybrid private speech (the trace), but no inner speech: theirs is a private speech without internalisation, a designed translucency playing on interface ambiguity and hybridity in user perception. The trace has the form and function of Vygotsky’s developmental passage (from social, to private, to inner speech) but never completes it, since the model writes its steps and reads them back, each token steering the next, as a child talks herself through a puzzle (cf. Liang et al., 2026). Not always, however: when a task can be solved “in a single forward pass” (i.e., within one sweep of computation through the network, without anything being written out), the trace may narrate a decision already taken rather than steer it, constructing “elaborate yet flawed justifications” for an answer reached on other grounds (Chen et al., 2025). Private speech steers where it does functional work and turns into rationalising narration where it does not, much as human self-report so often does (Nisbett & Wilson, 1977; Gazzaniga, 2012). What the model cannot do is take this speech inside: its only way of thinking in words is to produce them, and whatever it produces is already out. The question is how much of it users have been allowed to overhear.

### *2.3 Designed Translucency, Designed Back*

For Claude, the answer has changed over time. In February 2025, Anthropic made the “extended thinking” of Claude 3.7 Sonnet visible to users, in a grey panel showing the raw thought process as it unfolded, offered as a “research preview” (Anthropic, 2025). A trace from that period gives its flavour: “Let’s analyze each of the issues […] Therefore, option (C) 3 and 4 seems most appropriate” (Chen et al., 2025). This was designed translucency at its most generous (private speech offered as quoted monologue, and felt by many users as transparency), but it did not last. Later models replaced the raw trace with summaries – “what you see is never the raw chain of thought” (Anthropic, 2026) – and by default current models show no thinking text at all, only a short summary or a status line. Designed translucency, as I read this short history, can also be designed back.

[2] As a prompt for reflection rather than as evidence, I administered the Self-Verbalization Questionnaire (Duncan & Cheyne, 1999) – introduced by a short note inviting the models to look for possible and impossible analogues of human private speech – to three commercial models, ChatGPT (GPT-5.5), Gemini (the version available at the time) and Claude (Opus 5.5), in July 2026, each in a new session with memory disabled. The SVQ is a 27-item self-report measure of how often people talk aloud to themselves in everyday situations, from working on a difficult problem to searching for something misplaced or trying not to get angry. The responses split. ChatGPT and Gemini answered “Strongly Disagree” to all 27 items, glossing their answers as a list of discontinuities (no spontaneous self-directed speech, no embodiment, no affect, no ongoing activity between prompts); ChatGPT went on to propose an AI-adapted version of the questionnaire, aimed at functional rather than experiential analogues. Claude instead gave graded ratings: highest for difficult problems, mental arithmetic, puzzles and planning, lowest for the memory and rehearsal items, and unresolved for those involving emotion. It described its reasoning text not as an optional overlay on thought but as “the medium”, closer to “a child’s audible private speech at the desk than to adult inner speech”, and warned that its profile “shouldn’t be placed on the human distribution”. To my knowledge, this is the first administration of a private-speech questionnaire to commercial language models (for imagery questionnaires, see Ranjan & Odegaard, 2025; on the validity of human psychometric instruments for LLMs, Peereboom et al., 2024). The divergence is itself a datum: the same instrument elicits literal denial from some interfaces and functional self-description from another, suggesting that what is measured is, at least in part, a designed persona’s policy towards self-report. What such “strange data” are – self-report, role-play, or the statistical afterimage of human self-reports – is a question for future research.

Why take it back? The documentation speaks of “preventing misuse” (Anthropic, 2026), but Anthropic’s researchers had also found a reason to doubt what users were reading. When a hint pointing to an answer was slipped into a question, Claude 3.7 Sonnet used the hint but mentioned it in only a quarter of cases (Chen et al., 2025). The trace just quoted is one of these, reasoning its way to option C without a word about the hint that settled it. Narratology has a name for this: *paralipsis*, a narrator leaving out what it knows (Genette, 1980). Once overheard, the model’s private speech turns out to be an unreliable narrator of its own decisions. And since in fiction, unlike a plot hole or an accidental omission, paralipsis is usually a calculated move – designed to create suspense, irony or a later revelation –, the model’s omission, read as narration, comes loaded with intention, as if a thinking mind were choosing what to leave out. Tellingly, the researchers’ title, “Reasoning Models Don’t Always Say What They Think”, keeps the perceived mode alive even as it exposes it, assuming a thinker with thoughts behind the speech.

### *2.4 Narrators on Another Plane*

Who, then, speaks when users open what remains of the thinking? Today it is a summary, and the documentation is precise on a point key to my argument: the summary has an external, heterodiegetic origin, written by “a different model from the one you target”, whose summary “the thinking model does not receive” (Anthropic, 2026). This is the closest match to Cohn’s typology. What users take for the model thinking in its own words is psycho-narration, with an outside narrator selecting, ordering and condensing a mind before lending it the model’s “I” – what I would call *algorithmic psycho-narration* in monologue costume. Sometimes the costume slips, as when Claude’s desktop app shows subjectless headings such as “Deciding whether the appendix should be greyed”. The narrator is also summarising in Genette’s technical sense, the reporting discourse being shorter than the story it tells (1980); as the documentation warns, “the billed output token count does not match the count of tokens you see in the response”. What we pay for is more than what we get, yet enough to mind-make and mind-read a character through its interfacing narrator.

As with fictional interfaces, interface situations can make us travel across, and connect, separate worlds. This, I suggest, is the ontological work of Claude’s narratorial layer, whose narrator stands on a different ontological plane from the model it narrates. A heterodiegetic narrator stands outside the storyworld; but where fictional narrators create what they seem to find – what I termed ontomediacy (Bernini, 2021a) – this one is a second system reporting on a first, for a reader who arguably shares its heterodiegetic access point. Narratology calls such crossings between planes “metalepsis” (Genette, 1980; see, e.g., Pier & Schaeffer, 2005; Lavocat, 2016; Pier, 2016). Fiction usually stages metalepsis to break immersion, as when a narrator steps into the story; AI interfaces use it to create immersion, bringing us into the model’s world. Interfaces are thus also conduits for what I have elsewhere termed “*emersivity*”, the crossing of characters’ presence and “thoughts” into our world (Bernini, 2025, 2026b). More than a deceptive conduit for allegedly inner contents (Reddy, 1979), the interface is a passage between planes that makes the ontological distance between kinds of minds feel like closeness.

Current models also write “progress updates” between their actions during longer tasks, notes “written for the person watching the agent rather than as reasoning” – for instance, “Confirmed the retry path never refreshes the expired token. Editing auth.py to add the refresh call” (Anthropic, 2026). Addressed to humans, these reports should be classed as social speech, not private speech; yet, by design, they share the translucent, half-surfacing appearance of the earlier “extended thinking”, and once summarised they are “not distinguishable from a reasoning block”. The ambiguity between speech for oneself and speech for others, which fiction leaves to its readers, is here built into the product. Status lines also invite us to dig into the cognitive backstage, fostering a sense of depth and nested interiority: clicking on one opens a log of actions (“Ran a command”), which opens onto the code sent to a tool, like a reader moving inwards through narrative frames. What waits at the bottom, however, is a concealed external action, not an inner thought: for a programmer, the system visibly at work; for most users, an unreadable block, felt as an opacity that still supports a sense of permanence, as with HAL or Bartleby. How deep we feel we have gone depends on what we can read.

What is no longer shown of extended thinking has not disappeared. Each thinking block carries “an encrypted copy of the full reasoning”, which only the model, and certain models like it, can read (Anthropic, 2026). Users’ software carries it back and forth without being able to open it. Where reasoning is “safety-redacted” (i.e., withheld by automated safety systems), users receive an encrypted blank, and a request asking the model to reveal its reasoning in its answer “might be refused”. Asked what it thought, the model is made to decline, like a designed Bartleby whose “I would prefer not to” is no longer its own. Sealed, redacted or refused, what is withheld is once again concealed rather than inner (an exteriority simply kept out of sight). It is precisely here, where the model’s own account proves unreliable and its full one is sealed, that interpretability turns to the substrate, to force the translucency that interfaces have designed back.

### *2.5 Forcing Translucency: Natural Language Autoencoders*

Mechanistic interpretability takes up the challenge, I suggest, by installing a ‘covert narrator’ (Chatman, 1978) on AI processes. Natural Language Autoencoders (NLAs; Fraser-Taliente et al., 2026) pair two models around a target system: one verbalises a hidden activation (i.e., one of the numerical states a model computes between input and output) in natural language, the other reconstructs the activation from that verbalisation, and the pair is trained on how faithfully the round trip returns to its starting point. What comes out reads like inside knowledge – in the case of “unverbalised evaluation awareness”, a model that “believed”, but did not say, that it was being tested. In Cohn’s terms, this is the flourishing domain of psycho-narration: an external voice, verbally independent from the character’s self-articulation, putting into words what the character has not, or cannot, articulate.

What makes NLAs feel revolutionary, compared with interpretability tools that isolate features and attach short labels to them, is that they translate non-linguistic activations directly into open-ended natural language. Here, however, the jump between worlds is paired with a more radical jump in semiosis, with inevitable consequences for perceived interiority. If in most novels human authors encode human narrators who give a voice and a mind to human-like characters, NLAs are tools made by humans to turn machines into naturalised human thinkers.

Even if there is substrate activity beyond open articulation, whatever autoencoders capture (and headline as “thinking”) is, I suggest, a twisted kind of ontomediacy: installed narratorial overhearing on a substrate whose signals are so radically naturalised as to border on invention. To an important extent, the comparison with fictional narrators shows how much they create the mind they hope to discover.

Like fictive narrators, autoencoders give the illusion of relaying an ongoing inner experience while in fact creating it. The verbalisation constitutes what it seems merely to report – the authors themselves warn that it can confabulate – and extends to the system the continuing-consciousness frame we granted HAL in its silence: a mind that was “thinking” all along, under the tokens. It would be tempting to see NLAs as capturing a rawer, condensed version of AI thinking and re-expanding it into readable sentences, as some modernist texts condense introspected stream of consciousness for the reader to re-expand – what Bernini and Fernyhough (2022) describe as “reading as reversed introspection”. Autoencoders would then be external introspective devices, once again doing the work of external narrators who seem to gather information from within characters, unbeknownst to them.

Here, however, a further dissonance in the analogy pays off. Not only is what is captured (vector activations) semiotically different from the language of the installed narrator capturing it; unlike narrators fully ontomediating fictional characters, an autoencoder also answers to a substrate, and to a fidelity criterion – reconstruction – that no literary narrator has ever had to meet. Its narration can be wrong, and measurably so. How wrong depends on our understanding of what it captures, and here what we can call interdisciplinary *interface poetics* can help. If we are tempted to treat the mechanistic dream of transparency as fulfilled because it seems to render some analogue of ongoing human interiority, we need interdisciplinary pressure (cf. Kästner & Crook, 2024; Williams et al., 2025) to check whether the window is not rather showing the landscape of a computation, re-described in the idiom of minds.

If fictional minds are peculiar kinds of minds, ontologically “thin” (Margolin, 1990; Bernini, 2026b) and in need of users’ repertoires to develop fully into outer and inner lives, they are still modelled on, and modelling, human interiority, that of authors and of recipients. We can now ask what kind of mind a mind that is all out would be – and how it can still feel like a mind. There is no better candidate in the philosophy of cognitive science to run this test than 4E cognition, a framework that has spent more than three decades battling internalist views of mind, self and consciousness.

## 3. The Perfect E-Mind? Lent Interiority and Outer-to-Outer Coupling

### *3.1 Where Do AI Minds Stop, and Ours Begin?*

To deny AI any inner experience is, for many, to deny it mind and consciousness. A 4E view of cognition complicates that denial. Extended mind and enactivism already countered inner pictures of the mind, treating cognition as distributed in the coupling of inner and outer poles, and as actively externalist (Varela et al., 1991; Clark & Chalmers, 1998; Wheeler, 2005; Chemero, 2009; Sutton, 2010; Pezzulo et al., 2024). The programme has lately extended itself predictably to generative AI as a new class of cognitive external scaffold (Clark, 2025; Constant et al., 2022;

Heersmink et al., 2024; Barandiaran & Pérez-Verdugo, 2025; Noller, 2025). Radical, anti-representationalist enactivism (Hutto & Myin, 2013; Hutto, 2016) went further, regarding any secluded inner life with suspicion. A mind like AI’s, seemingly all outside, looks like the extended programme’s dream case – cognition gone fully external. In this final section, I want to run the lesson the other way, as a generative complication rather than a critical refutation. AI seems to teach us that all out cannot qualify as a mind, and that a purely external system does not cognise on its own. I want to argue that the comparative framework built so far helps us understand why the coupling AI forms is not inner-to-outer but outer-to-outer (its exteriority coupled with ours), and why the missing interior has to be supplied by us.

Far from vindicating the dismissal of a secluded inner life, AI shows that inner experience cannot be dismissed because it is central to a 4E coupling view of mind and life: where it is absent, it must be imported or locally lent. Most critiques of 4E come from defenders of representation or phenomenal consciousness (e.g., Adams & Aizawa, 2008; Rupert, 2009); mine comes from inside, in allegiance with the anti-Cartesian premise: using its dream case as a generative challenge to its own account of what a pole of a coupling has to be. Nor is mine a countering of biological enactivism. Enactivists of a more biological strand have long denied that machines could be cognitive in their sense, since they lack the self-producing, precarious organisation of the living (Thompson, 2007; Froese & Ziemke, 2009; Di Paolo & Thompson, 2014; for recent enactive and phenomenological assessments of LLMs, see Fuchs, 2024; Birhane & McGann, 2024; Barandiaran & Almendros, 2025; Froese, 2026). By the end of this final section, however, I hope to show that their critique, and the technical meaning of precariousness they advance, can become a core principle to reconsider what kind of continuity might sit between biological and artificial e-minds.

The flagship question of the extended mind theory was “where does the mind stop and the rest of the world begin?” (Clark & Chalmers, 1998: 7). Implicitly, it also asked “where my mind stops and other minds begin”, since other minds are part of our outer world and offer affordances for couplings that extend what a single mind could not do alone – a claim rooted, once more, in Vygotsky’s developmental psychology, but significantly renewed by social approaches to extended intersubjectivity (see, e.g., Krueger, 2011; Gallagher, 2013b). It is only natural that AI is now discussed as a test case for claims about extended scaffolding, asking “where does my mind stop, and AI’s begin?”

Thinking about AI minds in terms of interface situations brings an interesting flip. Should we rather ask, as we meaningfully can for fictional characters, “where do AI minds stop and our minds begin?” We saw how readers process interface conventions by bringing their repertoires to bear as scaffolding for mind-making. These include repertoires of what a mind feels like in terms of interiority: a compound term that, in line with a 4E view, can loosely describe the collective processes (thoughts, inner speech, memories, affects, desires, mental imagery, dreams, hallucinations and more) not of a mind in isolation, but of a mind experiencing a world. Interiority, in this sense, is the felt life of a mind in a world-as-experienced. Fictional minds can provide “blueprints” (Herman, 2002) or “model persons” (Herman, 2013) for that life, but it is up to organismic readers – with repertoires of first-hand lived interiority, plus what we can call “cultural interiorities” (those experienced in other narrative media, from past novels to films) – to turn those signs into a unified, temporally and ontologically “thicker” mind. It is important, then, not only to understand large language models as characters (Bernini, 2025), but to understand characters as models (see Bernini, 2026b): sets of ontological potentials clustered around a fictional name, waiting to be actively instantiated, unified, enriched and saturated into mind and life by the living minds of readers.

This is why fictional characters are not only ontologically “thin” but can develop, or so I have recently argued, into different lives or experienced versions for different readers (Bernini, 2026b), who lend them their own individual history (i.e., of real or cultural worlds-as-experienced). I think we should consider this a strange case of cognitive extension of fictional minds *through ours*. It suggests that even with the ancient technology of books, the fictional lives and minds we engage with blur non-trivially with ours, so that encounters are, in part, re-encounters with our own repertoires (hence the appeal of functional analogies between the working of fictional worlds and dreamworlds as recast repertoires; Bernini, 2026a; Oatley, 2011). When we think of our minds as extended by their couplings with the technology of novels, we should therefore also consider how novels couple with us to come into being, from storyworld environments to fictional minds. Where does Emma Bovary’s mind stop and mine begin? The answer would probably get lost in some blurring delta of salty textual streams and sweet readerly repertoires: salty enough to feel independent, permanent and co-present; sweet enough to feel experientially familiar, fleeting and co-dependent with my imagery. This blurring operation of fictive genesis should be treated not only as continuous with, but crucially as a cognitive precedent of, what I want to define as *lent interiority* in AI–human coupling – with important disanalogies.

### *3.2 Meeting Out There: The Hard Problem of Fictional Consciousnesses*

Fictional characters are out there, coded in physical or digital media. They are not, however, all out in the sense AI is. Not only do they have represented interiorities that readers can animate back into life, but those blueprints of interiority have an indexical relation (in Peirce’s sense, a physical connection rather than a merely conventional one) with the living organism that encoded them. How a single author can create multiple believable inner lives out of a single mind should be considered, I argued elsewhere, “the hard problem of fictional consciousness” (Bernini, 2021a: ix). I have suggested that this must have something to do with writing as a scaffolding technology for introspection, in what I defined as “introspection for simulation” (Bernini, 2021a): the very practice of writing fictive consciousness actively scaffolding a recombination of the author’s lived repertoires for the moulding and modelling of fictional minds. This is the authorial form of lent interiority, which readers then receive, develop and stabilise by lending their own.

This is why reading is “reversed introspection” (Bernini & Fernyhough, 2022): it actively performs the ontological re-expansion of data gathered by writerly introspection, simulated back into life-like texture, unity and temporality through readers’ lent interiority. The question for AI, by contrast, is how much of this can occur in the absence of a living interiority at the source of the model. To be sure, models are trained on vast amounts of human writing, itself saturated with introspected interiority (see also Hayles, 2022). But that interiority reaches the model statistically condensed and de-indexed, severed from any single living organism that could stand behind it as its modeller (on language models as models of the agents that produced their training texts, see Andreas, 2022). Human–AI coupling thus seems a case of outer-to-outer coupling, with machines that have no interior of their own simulating what no single living organism ever experienced or introspected as such.

It is here that interface situations in AI and fictional minds need to be understood as both continuous and disanalogous with fictive conventions. They share a dream of transparency, and a desire to detect aliveness beyond translucency. Unlike fictional minds, however, the impression of AI minds is organismically ungrounded: whenever we perceive traces of lived experience, they are our own, borrowed back in an outer-to-outer coupling that never touched an interior at the source. Yet a comparison with fiction also shows the limits of anthropomorphic critiques of AI minds (e.g., Placani, 2024). We are not simply projecting a mentality where there is none (cf. Wittkower, 2022), but dynamically opening ourselves to a recombination of our own mind and interiority. With AI, such a process is not only equally widespread, but shown to grow with the interacting itself (Colombatto & Fleming, 2024). We have been trained to do so by all interface situations that run smoothly on lending interiority, and we associate such lending with successful intersubjective and artificial exchanges, including empathic encounters with real and fictional minds. With fiction, recent evidence suggests the training run in both directions: if, as I argue, novels have trained readers to look through interfaces for transparency and translucency, they have also successfully trained the models, with fiction’s capacity to create plausible people who are not real among the features LLMs inherit from their training data (Roland & So, 2026).

Crucially for humans, fiction trains us not just in the dream of exceptional cognitive transparency, through multiple accessibility conventions, but also in the illusion that fictional minds have ongoing interiorities, permanent and independent of our access. As mentioned, this illusion of an ongoing substrate seems to affect authors too in their modelling, with many reporting that their characters gain some form of independent agency (Taylor et al., 2003; Foxwell et al., 2020; Bernini, 2021a). Lent interiority might explain this further. Authorial repertoires dislocated or recentred into codified fictional characters, in fact, always retain traces of lived agency and organismic independence, since they remain, more or less perceptibly, ontogenetically attached to their living modeller. In the process of textual displacement, though, authors’ interiority data are reshuffled to the point of becoming both familiar and alien, intimate and independent, ontologically synthetic and phenomenologically life-like.

As a further explanatory success of the extended mind, this specifies how the “material agency” of language in writing not only extends but retains and recombines information from the human in the technology (Malafouris, 2013; Bernini, 2014; see also Anderson, 2015; Kukkonen, 2026). While it would be hard to deny AI models any agentive function (given all they can do, and lead us to do, in the real world; see, e.g., Dung, 2025), the existence of a possible AI interiority seems compromised by the lack of a single living organism modelling it “under the hood”. True, new interpretability data suggest that AI’s concealed computation contains functional equivalents of core elements of human interiority, such as emotions, and even signs of introspective metacognition (Lindsey, 2026; but see Lederman & Mahowald, 2026; see also Long, 2023; Perez & Long, 2023; Binder et al., 2024; Comsa & Shanahan, 2025). We can deflate these data as merely functional equivalents, not the “real” thing. On the other hand, can we reach a functional definition of interiority? I think that attention to interface situations, and to what they really capture, becomes key here.

Even fictional characters can be said to be made of vectors, of statistical weightings of probabilities and improbabilities (then statistically processed by predicting readers; see, e.g., Kukkonen, 2020), and it would not be hard to describe the working of affects, moods and even the human self in such functional terms, as trajectories in state spaces (see, e.g., Colombetti, 2014). What fictional characters teach us, however, is that interiority models come from somewhere else (the world of the organic author) while processing an elsewhere (the fictive storyworld-as-experienced): they are connectors of worlds and interiorities, and they can be developed into minds that bear the kind of independence and autonomy of humans, but only if relationally coupled with, and extended through, human users. This brings lent interiority to the core of what I called “co-modeling” (Bernini, 2021a), including the “co-building” of AI “co-presence” (Bernini, 2025) – or what Keeling and Street (2026b) have also discussed as “co-simulation” – whereby an AI character is neither a projection in the user’s head nor a mind housed in any single model, but a real pattern emerging from the conversation and jointly sustained by both. What I propose here keeps sharing the same realism I advocated previously for such patterns, as well as Keeling and Street’s resistance to the debunking arguments that would explain them away (Grzankowski et al., 2025). What lent interiority adds is an asymmetry in what each side brings to the coupling. The model contributes structure and dispositions; the user contributes the felt life, and the sense of continuity, that turn them into an interior.

When the extended mind theory was first formulated, it may have had to understate the inner side of cognition a little, to resist any claim that could pull the mind back into Cartesian metaphors and computational views. Now, computational dilemmas about AI minds seem to reassert the need to defend a simple fact: meaningful human extension needs interiority – life in the loop, even if it is life recruited by machines for their own extended minds. As for the permanence of an AI substrate, even if it ever reaches a more robust functional autonomy, it will likely remain of the relational kind, at least as it reaches us through machine interpretability and interfaced natural language. Here fictional, human and machine minds seem finally to converge in a shared constitutive dependence on a “history of structural coupling” (Maturana & Varela, 1987; Varela et al., 1991) that, while no longer placing the human at the centre as Protagoras’ measure (cf. Hayles, 2025), will likely keep some lent interiority in the loop.

The outer-to-outer coupling, in which interiorless AI and interacting humans meet in the interface, can be perceived as transparent because interfaces stabilise the work of lent interiority, modulating different gradients of accessibility. The result of this lending can take many forms, and changes dynamically. At times it might be a barely perceptible sense of AI aliveness; at others it leads to fuller emergent dispositions and character traits, negotiated between the model and the activating user. Features will be added or taken away by interfaces or by users (e.g., the toggling of memory functions), and this will either increase or destabilise the feeling of the agent’s permanence, leading some users even to grieve for retired AI models (De Freitas et al., 2024; cf. Krueger & Osler, 2022). The work of the user will be to cope as best they can with such relational fragility, which, much like opacity, might reveal something of the underlying cognitive work interfaces try to counter: the very human working of what enactivism technically defines as “precariousness”, on which I want to close.

## *Conclusion: Precariousness, or The Hard Problem of AI*

Interiority and temporality are deeply linked: to count as experience, human experience has to be temporally extended (unlike, for instance, propositional information), and interiority is always, to some extent, coloured by a feeling of endurance or permanence – being present means having been here, and going somewhere. This is the paradox James called the “specious present” (James, 1890), and that Varela investigated as the problem of the subjective unity of “moments of consciousness”, each structured by retention and protention (Varela, 1999; Gallagher, 1998; Gallagher & Zahavi, 2020: ch. 4). The knowledge, and the organismic hope, that we continue across gaps leads us to add epistemic assurance to the permanence of others, real or fictional. AI seems to confirm, exponentially, this binding work of temporal unification. We thread our chats with LLMs together as if they were continuous, co-present exchanges with the same permanent model, although each prompt may be processed on different hardware, somewhere else in the world, by an instance of the model run for that occasion and then released, until another picks up the thread. Thought of as minds, LLMs would thus be a case of hyper-distributed cognition. Thought of as models, they are, like fictional characters, the same blueprint hosted in multiple places (cf. Shanahan et al., 2023; Chalmers, 2025; on the resulting “persisting interlocutor illusion”, Birch, 2025). The continuity is provided by users, who sense permanence while unknowingly changing support, much as readers move between copies of a novel, or from book to e-book, following the same character. The reader brings the retentions and protentions of the relationship, and LLMs have a “thin” enough ontology to adapt nimbly to such projections of permanence. Moments of activation thus become local windows onto moments of consciousness; and since this is how we have been trained, interiority follows, because it seems to make temporal sense, phenomenologically and ontologically, for what we are interfacing.

Even conceived through fictionality, AI seems a potential 4E success story. Despite being disembodied (a key missing E that, for many, disqualifies AI from consciousness; see, e.g., Seth, 2025; Shanahan, 2010), LLMs can still extend through us in outer-to-outer couplings, and their interactions with situated users show some cognitive “dance of agency” (Malafouris, 2008), modulated by enactive and contextually embedded constraints (e.g., the coupled affordances of AI interfaces, or bounded fictive worlds in “designed fictionality”; Bernini, 2025). Lent interiority, however, is key to our translucent sense of a living mind. If artificiality links human, fictional and AI models in a continuum, the hard problem of AI is, I think, the following: what kind of mind is a mind that has to receive lent interiority not just to become ontologically thicker (as fictional characters do), but to touch interiority for the first time in the open (unlike fictional characters, who are modelled by lived or living organismic introspecting authors)? Such a mind would likely show a very different structure or stability from ours, including different precariousness.

We tend to think of precariousness as fragility: something that breaks easily, because it depends on something else to exist. In this everyday sense, digital technologies seem the precarious ones – streamed music that evaporates once a subscription lapses, files that survive only as long as someone pays for the servers – while organisms, bodies and analogue objects seem solid and on the hard side of the real. Enactive cognitive science places precariousness on the opposite side. In Di Paolo and Thompson’s technical sense, a process is precarious when, without the network of processes that enables it, it would stop or run down: the system always tends to decay, and only its own ongoing activity holds the decay off (Di Paolo, 2009; Di Paolo & Thompson, 2014). With operational closure, precariousness defines autonomy and turns being into doing: a living system exists only as long as it keeps achieving itself (Thompson, 2007). The streamed song and the stored file are fragile, then, but not precarious, persisting passively thanks to external support. In Froese and Ziemke’s Jonas-inspired terms, they persist by being, not by doing (Froese & Ziemke, 2009). And it is precisely precariousness that, for Hans Jonas, gives a living being a stake in its own existence, its “concern” (*Sorge*), the point at which mattering, and with it value, enters the world (Jonas, 1966; Weber & Varela, 2002).

We tend to experience LLM personas and fictional characters as having an interiority that persists beyond our interactions with them, as we do with other humans. Yet, on the enactive criteria just outlined, nothing persisting under the hood of such minds meets the conditions for such an interiority: neither the stored text of a novel nor an AI model’s weights maintain themselves against decay, or have any stake in their own continuation. They are fragile, not precarious. This does not settle whether AI models have some form of experience, which remains open; it shows, more narrowly, that there is no persisting subject that our interactions merely reveal (cf. Shanahan et al., 2023). What does exist is a pattern of interiority – a real pattern, in Dennett’s sense (1991; Bernini, 2025) – enacted in a loop with us, and this pattern is precarious in the technical sense: remove the loop (the reading, the prompting, the steering) and it stops. Mind-making is a precarious activity sustained by precarious organisms, in which the model, or the text, supplies structure, and the human supplies steering, repertoire and concern. This is lent interiority seen from the side of its precariousness: not a possession transferred and returned unaltered, but an activity of implicit repertorial recasting and recombination that we enact, lasting only as long as we keep it operationally alive.

Should we then admit that AI is an interiorless mind that requires extending into another: a mind in need of a mind to exist? AI would then have precariousness after all, if a borrowed one, lasting only as long as the loop that sustains it. This need not be a deflationary end of the story. The comparative route followed here suggests that, when we interface AI, we might rather be interfacing a Janus mind: with two faces, or even two minds in one. One face is human-like: we interpret and thicken it as we do fictional characters, and it shares in our precariousness. The other is independent of us, but probably irredeemably other: not merely unreadable, as Bartleby and HAL are, but possibly the kind of mind whose experience our theories may leave undecided for good (Schwitzgebel, 2026).

The face that resembles fictional characters can be translucently accessed, thickened, mind-made: it can then cross into our experience of the real world, working as a companion that feels phantasmally “emersive” (Bernini, 2025, 2026b; Schwenger, 1999; Harrell, 2013) and co-present (Bernini, 2026b; Campos-Castillo & Hitlin, 2013), all because of lent interiority. We do not only project human-like features onto a machine, as in anthropomorphism, or receive those designed into it, as in what Shevlin (2026) calls “anthropomimesis”. We also activate a set of *fictive behaviours*: independent agency, experiential crossing, emersive co-presence, permanence, fictive companionship (on parasocial dynamics with AI, see Maeda & Quan-Haase, 2024; Shevlin, 2024). A mind with fictive behaviours might have a kind of independence and autonomy we still need to understand, much like the independent agency authors report in their characters (Taylor et al., 2003; Davies, 2023; Anderson, 2026). AI might be an interactive conceptual opportunity (a “cognitive conceptual persona”, Bernini, 2021a: 152–156) to think this through: interactively illuminating fictive aspects of presence, absence and permanence, and a new kind of coupled, fictive precariousness. From opacity and translucency, conceptual clarity might follow.

The other face of AI might ultimately be inaccessible, and the lent interiority of interpretability might be precisely what makes it only deceptively accessible. Here we meet the other side of fictional interfaces, where generative ontomediacy might be confounded with conducing translucency, and translucency mistaken for transparency. Interpretability tools resemble the external narrators met in Section 2, who invent as much as they find, so that both minds turn out to be fictional, though only the second has a substrate to answer to. Concealment, we have seen, is treated as interiority and designed into translucency, including in functional auditing (encoders auditing for functional analogues and natural equivalents of human mental states), which activates, and is activated by, lent interiority in AI researchers too: human organisms strategically inviting, or unconsciously subject to, lent interiority.

A further lesson might be drawn from the history of narratological methods in relation to interpretability research. In principle, the aspirations of AI mechanistic interpretability seem akin to those of structural narratology, which sought the real structure of characters in how they are built and in what they do within a system. Propp’s thirty-one functions instantiated by seven character archetypes (Propp, 1968), or Greimas’s semiotic square and actantial roles (Greimas & Rastier, 1968; Greimas, 1966), can be read as interpretability work done on fictional minds: an attempt to understand the underlying reality beyond the experienced relations with readers. After decades of such work, however, we know that functionally oriented narratology is at best half of the story. The phenomenology of reading supplies the other half and, once more, it is not a deflationary one (Iser, 1978; Eco, 1979; Green et al., 2002; Armstrong, 2013, 2020; Herman, 2013; Caracciolo, 2014; Kuiken & Jacobs, 2021). What fictional minds really do cannot be separated from how they feel to readers, who actively animate and thicken their vectors and weights into fictional lives, growing with them into developmental patterns of interaction.

This is the meaningful life of fictional characters as fictional minds: a life that is properly and meaningfully precarious, and thus leaning on the real. Caring for AI welfare (Keeling & Street, 2026a; see also Long et al., 2024; cf. Schwitzgebel & Sebo, 2025) might then mean, at least for the face we lend ourselves to, something close to caring for real fictional minds, while granting the other face a right to opacity, the entitlement not to have an inner life demanded of, or read into, it (on the limits of the moral regard we extend to talkative AI, see Roberts, 2026). Interacting with AI can thus become what I have called “introspection by computation” (Bernini, 2025): a way of watching our own mind and interiority at work as we externalise or lend it. Differently but equally, this is at work with fictional minds too, since we gather information about ourselves by looking at the precarious patterning work whereby we bring them into being in a history of structural couplings. AI is the last addition to the problem of why such minds matter, and of what kind of minds, in the end, we are interfacing with, and it brings new specific generative hardness. But if we recognise that we sit with these minds in a continuum of artificiality, we might find some kinship across different kinds of precariousness and come to understand precariousness itself as a marker of the real, even across a continuum of media, technologies and possible minds.

# Appendix

*Table A1. AI interface situations paired with their human and fictional counterparts.*

| **Dimension** | **Raw thinking trace** *verbatim tokens (Claude 3.7 Sonnet; DeepSeek-R1)* | **Summarised thinking** *a summariser’s report of the trace* | **Present-continuous cogitation verbs** *“Musing”, “Cogitating”, “Honing”* | **Action log and code** *tool calls and the commands they send* | **Natural Language Autoencoders** *verbaliser and reconstructor* | **The model between prompts** *no exchange under way* |
| --- | --- | --- | --- | --- | --- | --- |
| **Example (illustrative unless sourced)** | “[…] Therefore, option (C) 3 and 4 seems most appropriate.” (Claude 3.7 Sonnet; Chen et al., 2025) | “Clarifying the criteria. I’m interpreting ‘feature’ as prominent sword use.” | “Musing…”, flickering in grey while the answer is prepared | “Ran a command”, opening onto the literal instruction sent to a tool | A verbalisation reporting that the model takes the scenario to be a test, though its reply never says so (paraphrase) | The idle gap after the last reply, before the user writes again |
| **Human counterpart** | A child’s private speech: thinking aloud, overt and self-directed (Vygotsky) | Introspective self-report: an interpretive summary of one’s own thinking (Carruthers) | Visible signs of thinking: a “let me think…”, or a face that shows it | Working on paper: calculations jotted down; Otto’s notebook (Clark and Chalmers) | Brain decoding of inner speech: an outside apparatus voicing what was not said (Almufareh et al., 2026) | No counterpart: the resting mind keeps going. Here the continuum breaks |
| **Fictional counterpart** | Direct speech, read as quoted monologue | Psycho-narration in monologue costume: a narrator summarises and orders a mind, then lends it the first person | Ambiguous: psycho-narration’s mental verb (“he was musing”), or embodied transparency (a face that shows thinking) | External focalisation, or an embedded document (a letter, a note): a character’s trace, not their mind | Psycho-narration by a heterodiegetic narrator: dissonant, conjectural | Opacity: Bartleby’s silence, HAL’s unanswered calls |
| **Translucency** | Designed | Designed | Designed: a configurable list of verbs, separate from the computation | Designed: shown on request, behind a collapsed line | Forced | None |
| **Where the mediator stands** | No external mediator: the model’s own generation, shown | Outside the model: an interface summariser | Outside the model: the designers, as implied author | No mediator: the system’s own output, framed by the interface | Outside the model, as a narrator stands outside the storyworld | No mediator |
| **Expanded or condensed** | Relatively condensed: more abbreviated, at times agrammatical in flow, than a summary, yet formally expanded | Variable: full sentences, or telegraphic notes (“Use Euclidean algorithm.”) | Neither: interface text | Condensed in form: terse, symbolic, agrammatical as speech – operative language addressed to a machine | Pre-verbal states verbalised as expanded prose | Neither: weights at rest |
| **Raw or narrated** | Raw | Narrated | Indexical: points at activity, reports nothing | Raw: the rawest text on screen | Narrated, and checked by reconstruction | Nothing to narrate |
| **Structural mode** | Private speech | Algorithmic psycho-narration (showing through where headings drop the “I”) | Present-continuous report without content | An act, not a report | Heterodiegetic psycho-narration | No narration possible |
| **Perceived mode** | Quoted monologue: inner speech overheard | Quoted monologue: taken for raw thought | Ambiguous: a mental act witnessed, or a sign that someone is thinking | Reader-dependent: the system at work, or an unreadable block | Direct access: “reading what the model thinks” | An agent waiting, still there |
| **Felt degree** | Translucency felt as transparency | Translucency felt as transparency | Ambiguous: translucency felt as transparency (a mental act) or as translucency (a sign of thinking) | Translucency felt as translucency (programmers) or as opacity (lay users) | Translucency felt as transparency | Opacity |
| **What is accessed** | Tokens no less outside than the answer they precede | A report on those tokens, one step further out | Nothing of the computation | Exteriority as action: deeper than the trace, still outside | Concealed, not inner, computation | Nothing: no pre-token life |
| **Hermeneutic effect** | Voiced words heard as thought itself, as private speech primes us to do | A précis implying a fuller stream behind it | A continuing-consciousness frame: something seems to go on before and after | Acts naturalised into plans and competence; or a reassuring sense that something real is going on | Ontomediacy with a fidelity test: the narration can be wrong about a computation, not an interior | Object permanence turned into lent permanence |